\pdfoutput=1
\documentclass{article}

\usepackage{arxiv}

\usepackage[utf8]{inputenc} 
\usepackage[T1]{fontenc}    
\usepackage[hyphens]{url}   
\usepackage{booktabs}       
\usepackage{amsfonts}       
\usepackage{amsmath}
\usepackage{nicefrac}       
\usepackage{microtype}      
\usepackage{graphicx}
\usepackage[table]{xcolor}
\usepackage{array}
\usepackage{textcomp}
\usepackage[section]{placeins} 
\usepackage[font=small,labelfont=bf,labelsep=period]{caption}
\usepackage[numbers,square,sort&compress]{natbib}
\usepackage{hyperref}       
\usepackage{doi}

\hypersetup{colorlinks=true, linkcolor=blue!50!black, citecolor=blue!50!black, urlcolor=blue!50!black}


\newcommand{\tabnote}[1]{\par\smallskip\begin{minipage}{\linewidth}\footnotesize\raggedright #1\end{minipage}}

\title{Detection of AI-generated text in titles and abstracts of fifteen rheumatology journals (2021--2026)}

\newcommand{\orcid}[1]{\href{https://orcid.org/#1}{\includegraphics[scale=0.06]{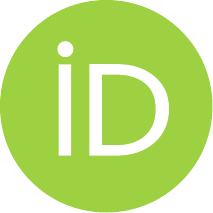}}\hspace{1mm}}

\author{%
  \orcid{0000-0002-1591-0467}Alfredo Madrid-García\textsuperscript{1,*} \And
  \orcid{0000-0001-5070-4178}Beatriz Merino-Barbancho\textsuperscript{1}
}

\date{%
  \small
  \textsuperscript{1}Independent researcher, Madrid, Spain\\[4pt]
  \textsuperscript{*}Corresponding author: Alfredo Madrid-García, Madrid, Spain. E-mail: \href{mailto:fredymad@msn.com}{\texttt{fredymad@msn.com}}%
}

\renewcommand{\headeright}{A Preprint}
\renewcommand{\undertitle}{A Preprint}
\renewcommand{\shorttitle}{AI-generated text in rheumatology journals}

\hypersetup{
  pdftitle={Detection of AI-generated text in titles and abstracts of fifteen rheumatology journals (2021--2026)},
  pdfauthor={Alfredo Madrid-García, Beatriz Merino-Barbancho},
  pdfkeywords={Artificial intelligence, Large language models, Scientific writing, Scholarly publishing, Bibliometrics, Rheumatology},
}

\begin{document}
\maketitle

\begin{abstract}
\textbf{Objectives:} To estimate the annual proportion of abstracts classified as containing AI-generated text in rheumatology journals from 2021 to 2026, and to compare first-, second- and third-quartile journals.

\textbf{Methods:} We analyzed a stratified random sample of 3,150 English abstracts of at least 150 words, of any publication type, entering PubMed between 1 January 2021 and 1 December 2026 in 15 MEDLINE-indexed rheumatology journals. We included the five eligible highest-impact journals in each of the first three quartiles (1,050 per quartile). Each title and abstract was classified as one text with Pangram 4.1 (primary outcome, $\geq$1 AI-generated segment) and GPTZero (2026-11-04-base; AI-generated or mixed). We compared periods (2024--2026 vs 2021--2022), quartile groups and first-author countries.

\textbf{Results:} Pangram classified 0 of 600 abstracts from 2021--2022 as containing AI-generated text, compared with 1.0\% in 2023, 3.3\% in 2024, 16.0\% in 2025 and 39.5\% in 2026. The proportion was 19.6 percentage points higher in 2024--2026 than in 2021--2022 (95\% CI 17.9 to 21.3). Within 2024--2026, it was 14.0\% in first-quartile, 20.5\% in second-quartile and 24.3\% in third-quartile journals (third minus first, 10.3 points; 95\% CI 6.3 to 14.2), and higher for first authors from non-English-majority countries (23.1\% vs 10.6\%). GPTZero showed a similar period increase (23.3 points; 95\% CI 21.5 to 25.1; 43.7\% in 2026) and agreed substantially with Pangram (kappa 0.73; 95\% CI 0.70 to 0.77).

\textbf{Conclusions:} No abstract from 2021--2022 was classified as containing AI-generated text, but more than a third were in 2026, more often in third- than in first-quartile journals.
\end{abstract}


\paragraph{Key messages}\mbox{}

\smallskip\noindent\textbf{What is already known on this topic}\par
\noindent Large language models are widely used to write scientific articles, but disclosure is incomplete and AI-generated text had not been measured in rheumatology journals.\par

\smallskip\noindent\textbf{What this study adds}\par
\noindent In fifteen MEDLINE-indexed rheumatology journals, abstracts classified as containing AI-generated text increased from none in 2021--2022 to 39.5\% in 2026, with higher proportions in Q3 than in Q1 journals. Two independent AI detectors confirmed the pattern.\par

\smallskip\noindent\textbf{How this study might affect research, practice or policy}\par
\noindent Editors and readers should expect AI-generated text in a substantial share of rheumatology abstracts; disclosure policies may need to be paired with transparent reporting of how AI was used.\par

\section{Introduction}\label{sec:introduction}

Writing a research article requires scientific judgment~\citep{Bergstrom2025} and the ability to communicate findings clearly. Authors must decide how to interpret their results and whether these support their conclusions, and then present them so that readers can understand and assess them. Large language models (LLMs) can now assist at almost every stage of this process~\citep{Brainard2025,Lu2026}. They can propose research hypotheses~\citep{Gottweis2026}, translate or edit an author's draft, write individual sections and, in some cases, produce complete articles~\citep{Lu2026}.

Using an LLM to write is not in itself misconduct~\citep{ICMJE2026}. Editorial bodies allow its use when authors disclose it and remain accountable for the content~\citep{ICMJE2026,Fedorchenko2026}. The journals of the American College of Rheumatology (ACR) adopted a comparable position in 2023~\citep{Solomon2023}, and 77.6\% of 58 rheumatology journals now have an explicit policy on artificial intelligence (AI), although requirements vary between higher and lower-impact journals~\citep{Fedorchenko2026}. The risk lies in what authors delegate without checking. LLMs can hallucinate references~\citep{Hueber2023} and AI research agents built on them have even invented data~\citep{Jones2026}. Disclosure tells readers which parts of the work the authors did themselves, although few submissions disclosed AI use~\citep{AlFayyad2026,Perlis2026}.

Because disclosure is incomplete, the contribution of LLMs to the published literature has to be estimated from the text itself. Several detectors have been developed in recent years to detect AI-generated text, including commercial detectors such as Pangram~\citep{Glickenhaus2026}, Originality.ai and GPTZero~\citep{Adam2026}, as well as open-source methods such as Binoculars and Fast-DetectGPT~\citep{Wu2025}. These tools assign each text a score or label indicating how likely it is to contain LLM-generated writing, and some also estimate which part of the text is affected. Because detectors can yield false positives, estimating the proportion of texts classified as AI-generated requires a pre-ChatGPT reference period to establish a baseline for interpreting subsequent increases~\citep{Naddaf2025,Kobak2025,Liang2025}.

These detectors have already been applied to the medical literature. For instance, they have been used to screen conference abstracts in oncology~\citep{Howard2024}, hematology~\citep{Charles2026} and otolaryngology~\citep{Patel2024}. Similar tools have been applied to abstracts of manuscripts submitted to oncology journals~\citep{Evanko2025}, to manuscripts submitted to a neurology journal~\citep{Kowalski2026}, to full-text articles in biomedical journals~\citep{She2026}, and to abstracts published in orthopedic surgery~\citep{Pesante2024}, dermatology~\citep{Wolber2025}, and obstetrics and gynecology journals~\citep{Perone2026}. In rheumatology, although an early viewpoint in \emph{Annals of the Rheumatic Diseases} warned in 2023 that LLMs could act as ghostwriters for scientific abstracts~\citep{Verhoeven2023}, no study has specifically measured AI-generated text in the rheumatology literature.

This gap is relevant because LLM use is already common in the specialty. In an international survey by the Emerging EULAR Network (EMEUNET) of 461 rheumatology professionals from 59 countries, 64.5\% of those who answered the question on LLM use reported using these tools to correct text or refine grammar~\citep{Bella2026}. Moreover, in a national survey of 172 German rheumatologists, 29 of the 60 respondents who used LLMs at least once a month (48.3\%) reported using them for scientific writing~\citep{Holzer2024}.

The objectives of this study were (1) to estimate the annual proportion of abstracts classified as containing AI-generated text in rheumatology journals from 1 January 2021 to 1 December 2026; (2) to compare 2024--2026 with the reference period (2021--2022); and (3) to describe the differences between the five first-quartile, five second-quartile and five third-quartile journals with the highest impact factor in 2024--2026.

\section{Methods}\label{sec:methods}

\subsection{Study design}

\begin{figure}[tbp]
\centering
\includegraphics[width=\linewidth,height=0.82\textheight,keepaspectratio]{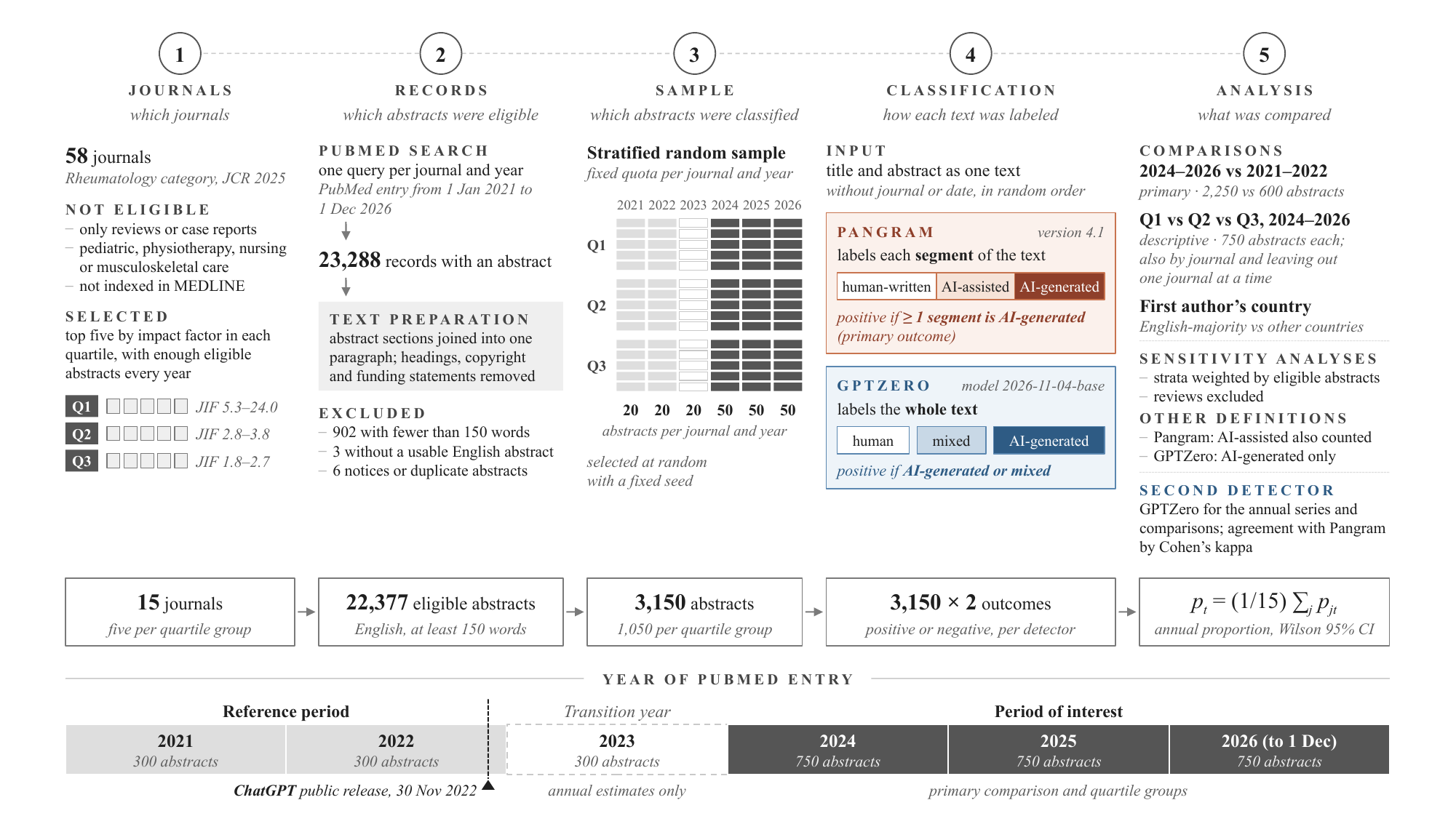}
\caption{Study design. Drafted with large language model assistance; content verified by the authors.}\label{fig:1}
\end{figure}

We included records that entered PubMed between 1 January 2021 and 1 December 2026 and assigned each record to the year of its PubMed entry date. For each record, we concatenated the article title and abstract, and submitted the combined text to both detectors, Pangram 4.1 and GPTZero (2026-11-04-base), as a single input. We defined 2021--2022 as the reference period, which largely preceded the public release of ChatGPT on 30 November 2022. We treated 2023 as a transition year and January 2024 through 1 December 2026 as the period of interest (Figure~\ref{fig:1}).

\subsection{Journal panel}

We selected fifteen adult clinical rheumatology journals from the 58 titles in the Rheumatology category of the 2025 Journal Citation Reports (JCR). We excluded journals that publish only reviews or case reports, pediatric journals, journals focused on physiotherapy, nursing or musculoskeletal care, and journals not indexed in MEDLINE. Within each quartile, the remaining journals were ranked by Journal Impact Factor (JIF), and the five highest-ranked journals that had at least as many eligible abstracts as the required sample size in every study year were selected (Supplementary Methods~\ref{sec:S1}). Table~\ref{tab:1} lists the fifteen journals.

\begin{table}[tbp]
\caption{Journals in the panel and PubMed records with an abstract, 2021--2026.}\label{tab:1}
\centering\small
\setlength{\tabcolsep}{4pt}
\begin{tabular}{@{}>{\raggedright\arraybackslash}p{\dimexpr(\linewidth-8\tabcolsep)*3600/8272\relax}>{\raggedleft\arraybackslash}p{\dimexpr(\linewidth-8\tabcolsep)*800/8272\relax}>{\raggedleft\arraybackslash}p{\dimexpr(\linewidth-8\tabcolsep)*1100/8272\relax}>{\raggedleft\arraybackslash}p{\dimexpr(\linewidth-8\tabcolsep)*1350/8272\relax}>{\raggedleft\arraybackslash}p{\dimexpr(\linewidth-8\tabcolsep)*1422/8272\relax}@{}}
\toprule
\textbf{Journal} & \textbf{JIF 2025} & \textbf{Open access, \%}\textbf{\textsuperscript{a}} & \textbf{Records}\textbf{\textsuperscript{b}} & \textbf{Eligible}\textbf{\textsuperscript{c}} \\
\midrule
\multicolumn{5}{@{}l}{\textbf{Q1 group}}\\
Annals of the Rheumatic Diseases & 24.0 & 46 & 1,049 & 1,027 \\
Arthritis \& Rheumatology & 9.9 & 45 & 1,124 & 1,094 \\
Osteoarthritis and Cartilage & 9.2 & 49 & 885 & 868 \\
Arthritis Research \& Therapy & 5.4 & 100 & 1,432 & 1,409 \\
RMD Open & 5.3 & 100 & 1,378 & 1,345 \\
\addlinespace[3pt]
\multicolumn{5}{@{}l}{\textbf{Q2 group}}\\
Seminars in Arthritis and Rheumatism & 3.8 & 38 & 1,082 & 1,016 \\
Journal of Rheumatology & 3.7 & 4 & 963 & 835 \\
Rheumatology International & 3.5 & 43 & 1,493 & 1,442 \\
Clinical and Experimental Rheumatology & 3.2 & 2 & 1,543 & 1,424 \\
BMC Musculoskeletal Disorders & 2.8 & 100 & 6,358 & 6,286 \\
\addlinespace[3pt]
\multicolumn{5}{@{}l}{\textbf{Q3 group}}\\
Clinical Rheumatology & 2.7 & 23 & 2,512 & 2,444 \\
Modern Rheumatology & 2.1 & 32 & 776 & 755 \\
International Journal of Rheumatic Diseases & 2.0 & 17 & 1,106 & 957 \\
Journal of Clinical Rheumatology & 1.9 & 11 & 468 & 446 \\
Lupus & 1.8 & 9 & 1,119 & 1,029 \\
\midrule
\textbf{Total} &  &  & \textbf{23,288} & \textbf{22,377} \\
\bottomrule
\end{tabular}
\tabnote{\textsuperscript{a}Citable items published in 2023--2025 as gold open access, including hybrid articles, 2025 Journal Citation Reports. \textsuperscript{b}Records with an abstract that entered PubMed between 1 January 2021 and 1 December 2026. \textsuperscript{c}English abstracts of at least 150 words after text preparation, excluding notices about another article and duplicate abstracts. JIF, journal impact factor; Q1, Q2 and Q3, first, second and third quartiles of the Rheumatology category.}
\end{table}

\subsection{Data source and eligibility}

We searched PubMed through the NCBI E-utilities on 3 and 5 December 2026, with one query per journal and year (Supplementary Methods~\ref{sec:S2}). Records of any publication type were eligible if they had a scientific abstract in English of at least 150 words after text preparation; we set this threshold because detectors are less reliable with short texts~\citep{Glickenhaus2026}. We joined the sections of each abstract into a single paragraph and removed section headings, whose format varies between journals, and accompanying text such as copyright lines and funding statements (Supplementary Methods~\ref{sec:S3}).

We removed duplicated records. Each record (PMID) was counted once and in a single year. Notices about another article (retraction notices, expressions of concern and errata) were excluded, and when the same abstract appeared more than once in a journal, only the earliest record was kept (Supplementary Methods~\ref{sec:S4}).

\subsection{Sampling}

We drew a stratified random sample with fixed quotas per journal and year. The quotas were 20 abstracts in each year from 2021 to 2023 and 50 in each year from 2024 to 2026 (210 abstracts per journal, 1,050 per quartile group and 3,150 in total). Abstracts from 2023 were included in the annual estimates but not in the comparisons between periods or between quartile groups. Within each stratum, abstracts were selected at random with a fixed seed (Supplementary Methods~\ref{sec:S5}).

\subsection{Classification of AI-generated text}

Abstracts were classified with Pangram 4.1 (Pangram Labs), a commercial detector of AI-generated text. Pangram labels each segment of a text as human-written, AI-assisted or AI-generated and reports the fraction of the text in each category. Light copy-editing, literal translation and spelling or grammar corrections are meant to be labeled human-written, whereas AI-assisted denotes text co-written by a person and an LLM.

We submitted each text, without journal or date, through the provider's batch interface on 5 December 2026. Batches, each from a single journal and year, and the abstracts within each batch were sent in random order. We recorded the model version returned for each abstract (Supplementary Methods~\ref{sec:S6}).

To assess whether the findings depended on the detector, the same texts were also classified, in the same order, with a second commercial detector, GPTZero (model version 2026-11-04-base, detector version 5.0b), on 5 and 6 December 2026. GPTZero labels each text as human, mixed or AI-generated. An abstract was considered positive by GPTZero if it was labeled as AI-generated or mixed (i.e., text containing both human-written and AI-generated parts), analogous to a Pangram abstract in which only some segments are labeled as AI-generated (Supplementary Methods~\ref{sec:S6}).

\subsection{Outcomes}

The primary outcome was the presence of AI-generated text, defined as at least one segment of the title-and-abstract text classified as AI-generated. The secondary outcome also counted segments classified as AI-assisted. We restricted the primary outcome to AI-generated segments to match the study question and obtain a conservative estimate. For each abstract, we also recorded the journal, group, year, length and PubMed publication types.

\subsection{Statistical analysis}

The fifteen journals were analyzed as a fixed panel of strata rather than as a sample of journals. The annual proportion of positive abstracts was the mean of the fifteen journal proportions, which gives each journal the same weight and equals the pooled proportion. Period estimates gave the same weight to each year. Proportions are reported with Wilson score 95\% confidence intervals (CIs) and, when no abstract in a period was positive, with the upper limit of the exact Clopper--Pearson 95\% CI. Differences between proportions were estimated with Newcombe's hybrid score method (Supplementary Methods~\ref{sec:S7}).

The primary analysis compared 2024--2026 (2,250 abstracts) with 2021--2022 (600 abstracts). Secondary, descriptive analyses compared the three groups in 2024--2026 (750 abstracts each), with differences between each pair of groups, proportions by journal and estimates leaving out one journal at a time. We conducted two sensitivity analyses, consisting of (1) weighting each journal-year stratum by its number of eligible abstracts, to estimate the proportion among all eligible abstracts in these journals rather than in the average journal; and (2) excluding the 431 abstracts labeled by PubMed as reviews, systematic reviews or meta-analyses, whose share decreased between periods (Supplementary Methods~\ref{sec:S8}). The primary comparison was also repeated with the secondary outcome and, with GPTZero, counting only abstracts labeled AI-generated as positive. The annual series, the primary comparison and the comparisons between groups were repeated with GPTZero, and agreement between the two detectors, overall, by year and by quartile group, was described with Cohen's kappa and its 95\% CI. Proportions were also described by the country of the first author's first affiliation in PubMed, grouped into countries where English is the majority language and all others (Supplementary Methods~\ref{sec:S9}). Statistical analyses were performed using Python 3.13.

\section{Results}\label{sec:results}

From the records with an abstract that entered PubMed in the fifteen journals (Table~\ref{tab:1}), we excluded 902 abstracts with fewer than 150 words, 3 records without a usable English abstract and 6 notices or duplicates (Supplementary Table~\ref{tab:S1}). The random sample comprised 3,150 of the eligible abstracts (14.1\%; 3.3\% to 47.1\% by journal), 1,050 in each quartile group (median 249 words, IQR 234--269; 266 words with the title, IQR 249--287), 2,772 of them structured.

\begin{figure}[tbp]
\centering
\includegraphics[width=\linewidth,height=0.82\textheight,keepaspectratio]{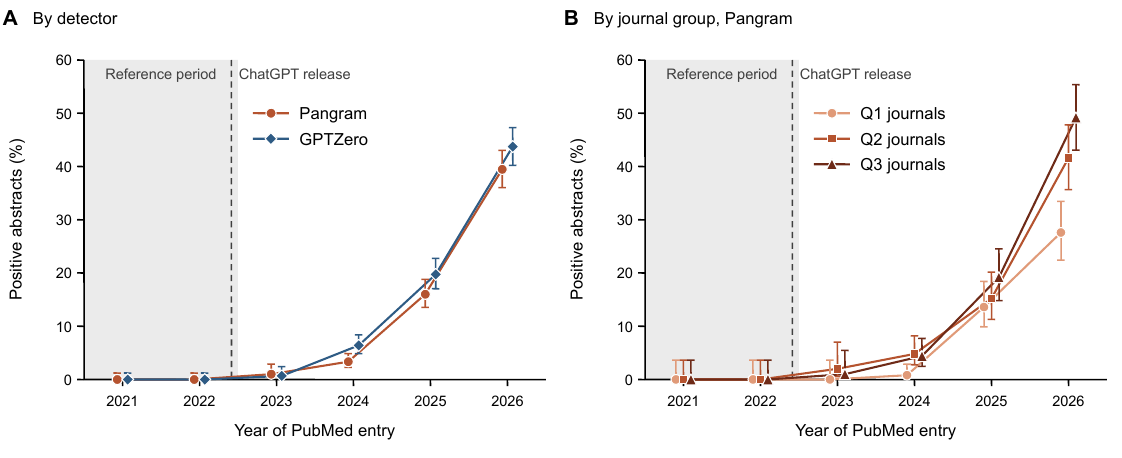}
\caption{Annual proportion of titles and abstracts classified as containing AI-generated text, 2021--2026. (A) By detector, Pangram and GPTZero. (B) By journal group, with Pangram.}\label{fig:2}
\end{figure}

With Pangram, no abstract from 2021 or 2022 was classified as containing AI-generated text (Figure~\ref{fig:2}A and Table~\ref{tab:2}). The proportion then rose every year, to more than a third of abstracts in 2026, and was higher in 2024--2026 than in the reference period (primary comparison). In 234 of the 444 positive abstracts (53\%), every segment was labeled AI-generated (median share of words in AI-generated segments, 1.00; IQR 0.35--1.00), and no segment was flagged as humanized.

\begin{table}[tbp]
\caption{Abstracts classified as containing AI-generated text, by detector.}\label{tab:2}
\centering\small
\setlength{\tabcolsep}{4pt}
\begin{tabular}{@{}>{\raggedright\arraybackslash}p{\dimexpr(\linewidth-6\tabcolsep)*3900/9072\relax}>{\raggedleft\arraybackslash}p{\dimexpr(\linewidth-6\tabcolsep)*1172/9072\relax}>{\raggedleft\arraybackslash}p{\dimexpr(\linewidth-6\tabcolsep)*2000/9072\relax}>{\raggedleft\arraybackslash}p{\dimexpr(\linewidth-6\tabcolsep)*2000/9072\relax}@{}}
\toprule
 & \textbf{Abstracts} & \textbf{Pangram} & \textbf{GPTZero} \\
\midrule
\multicolumn{4}{@{}l}{\textbf{\emph{Positive abstracts by year of PubMed entry, n (\%; 95\% CI)}}}\\
2021 & 300 & 0 (0; 0 to 1.22)\textsuperscript{a} & 0 (0; 0 to 1.22)\textsuperscript{a} \\
2022 & 300 & 0 (0; 0 to 1.22)\textsuperscript{a} & 0 (0; 0 to 1.22)\textsuperscript{a} \\
2023 & 300 & 3 (1.0; 0.3 to 2.9) & 2 (0.7; 0.2 to 2.4) \\
2024 & 750 & 25 (3.3; 2.3 to 4.9) & 48 (6.4; 4.9 to 8.4) \\
2025 & 750 & 120 (16.0; 13.6 to 18.8) & 148 (19.7; 17.0 to 22.7) \\
2026\textsuperscript{b} & 750 & 296 (39.5; 36.0 to 43.0) & 328 (43.7; 40.2 to 47.3) \\
\addlinespace[3pt]
\multicolumn{4}{@{}l}{\textbf{\emph{Primary comparison, n (\%; 95\% CI)}}}\\
2021--2022 (reference period) & 600 & 0 (0; 0 to 0.61)\textsuperscript{a} & 0 (0; 0 to 0.61)\textsuperscript{a} \\
2024--2026 & 2,250 & 441 (19.6; 18.0 to 21.3) & 524 (23.3; 21.6 to 25.1) \\
Difference, percentage points (95\% CI) &  & 19.6 (17.9 to 21.3) & 23.3 (21.5 to 25.1) \\
\addlinespace[3pt]
\multicolumn{4}{@{}l}{\textbf{\emph{Journal groups, 2024--2026, n (\%; 95\% CI)}}}\\
Q1 journals & 750 & 105 (14.0; 11.7 to 16.7) & 125 (16.7; 14.2 to 19.5) \\
Q2 journals & 750 & 154 (20.5; 17.8 to 23.6) & 180 (24.0; 21.1 to 27.2) \\
Q3 journals & 750 & 182 (24.3; 21.3 to 27.5) & 219 (29.2; 26.1 to 32.6) \\
Q3 $-$ Q1, percentage points (95\% CI) &  & 10.3 (6.3 to 14.2) & 12.5 (8.3 to 16.7) \\
Q2 $-$ Q1, percentage points (95\% CI) &  & 6.5 (2.7 to 10.3) & 7.3 (3.3 to 11.4) \\
Q3 $-$ Q2, percentage points (95\% CI) &  & 3.7 ($-$0.5 to 7.9) & 5.2 (0.7 to 9.6) \\
\addlinespace[3pt]
\multicolumn{4}{@{}l}{\textbf{\emph{Sensitivity analyses, difference between periods, percentage points (95\% CI)}}}\\
Strata weighted by their number of eligible abstracts &  & 22.5 (19.9 to 24.9) & 26.1 (23.4 to 28.7) \\
Reviews, systematic reviews and meta-analyses excluded &  & 18.1 (16.3 to 19.9) & 21.6 (19.7 to 23.5) \\
\addlinespace[3pt]
\multicolumn{4}{@{}l}{\textbf{\emph{Other definitions of a positive abstract, difference between periods, percentage points (95\% CI)}}}\\
AI-assisted segments also counted (secondary outcome) &  & 21.7 (20.0 to 23.5) & --- \\
Only abstracts labeled AI-generated &  & --- & 11.8 (10.4 to 13.2) \\
\bottomrule
\end{tabular}
\tabnote{Percentages give each journal and year the same weight and equal the proportions of the counts shown, because every journal contributed the same number of abstracts each year. An abstract was positive with Pangram if at least one segment was labeled AI-generated and with GPTZero if the text was labeled AI-generated or mixed. Confidence intervals are Wilson score intervals for proportions and Newcombe hybrid score intervals for differences. \textsuperscript{a}No positive abstract; upper limit of the exact Clopper--Pearson 95\% CI. \textsuperscript{b}1 January to 1 December 2026. Q1, Q2 and Q3, the five journals with the highest JIF in the first, second and third quartiles.}
\end{table}

In 2024--2026, the proportion of positive abstracts was lowest in Q1 journals and highest in Q3 journals (Table~\ref{tab:2}). The confidence intervals for the differences of Q2 and Q3 journals from Q1 journals excluded zero, whereas the interval for Q3 versus Q2 journals did not. Q3 journals had a higher proportion than Q1 journals in each year (2024, 4.4\% vs 0.8\%; 2025, 19.2\% vs 13.6\%; 2026, 49.2\% vs 27.6\%; Figure~\ref{fig:2}B), with Q2 journals at 4.8\%, 15.2\% and 41.6\%. When each journal was left out in turn, the difference ranged from 8.4 to 12.4 points for Q3 $-$ Q1, from 3.5 to 9.3 for Q2 $-$ Q1 and from 0.9 to 6.8 for Q3 $-$ Q2. Across journals, the 2024--2026 proportion ranged from 6.7\% in Annals of the Rheumatic Diseases to 32.7\% in Rheumatology International (Supplementary Figure~\ref{fig:S1}). In each of the fifteen journals, the proportion rose from 2024 to 2025 and again to 2026 (Supplementary Data S1).

The difference between periods was similar in both sensitivity analyses, when strata were weighted by their number of eligible abstracts and after excluding 431 reviews, systematic reviews and meta-analyses, and for the secondary outcome, which also counted AI-assisted segments (Table~\ref{tab:2}). Abstracts with AI-assisted but no AI-generated segments made up 1.9\% to 2.4\% of each year from 2024 and none in 2021--2023. The 20 abstracts resubmitted for repeatability (Supplementary Methods~\ref{sec:S6}) received identical classifications.

GPTZero showed the same pattern, with no positive abstract in 2021--2022 and higher proportions than Pangram from 2024 onwards (Figure~\ref{fig:2}A and Table~\ref{tab:2}). The difference between periods remained, although smaller, when only abstracts labeled AI-generated were counted. In 2024--2026, Q3 journals again had the highest proportion and Q1 journals the lowest. The detectors agreed on 93.0\% of abstracts (kappa 0.73; 95\% CI 0.70 to 0.77) and on 90.4\% of those from 2024--2026 (kappa 0.71; 0.68 to 0.75); kappa was 0.71 in each quartile group and lower in 2024 (0.44), when few abstracts were positive (Supplementary Table~\ref{tab:S2}). Overall, 375 abstracts were positive with both, 69 with Pangram only and 151 with GPTZero only, 111 of which GPTZero labeled mixed; 30 of these 151 abstracts had segments that Pangram labeled AI-assisted. GPTZero's 20 repeated classifications were also identical.

The country of the first author was available for 3,086 abstracts (98.0\%; Supplementary Methods~\ref{sec:S9}). First authors from countries where English is not the majority language contributed a larger share of abstracts in Q3 than in Q1 journals. In 2024--2026, their abstracts were classified as containing AI-generated text about twice as often as those from English-majority countries, with both detectors, and within this group the proportion was again lowest in Q1 and highest in Q3 journals (Supplementary Table~\ref{tab:S3}).

\section{Discussion}\label{sec:discussion}

In fifteen MEDLINE-indexed rheumatology journals, no abstract entering PubMed in 2021 or 2022 was classified as containing AI-generated text. However, in 2026, Pangram classified more than a third of abstracts as containing AI-generated text, and GPTZero more than two in five. The two detectors agreed on most abstracts and showed the same pattern, so the trend is unlikely to reflect the behavior of a single tool. Most of the increase occurred in 2025 and 2026, more than two years after the release of ChatGPT, which may reflect both a gradual uptake in rheumatology writing and the time between drafting and publication, since published articles reflect earlier writing practices~\citep{She2026}.

Over 2024--2026, the proportion was lowest in first-quartile journals, intermediate in second-quartile journals and highest in third-quartile journals, which exceeded first-quartile journals in every year from 2024. This should not be read exclusively as an effect of the impact factor itself, because the groups may also differ in open access and article mix, and Q3 journals had more first authors from countries where English is not the majority language. The gradient, however, persisted among these authors, and proportions varied widely between journals within each group. With five journals per group, these comparisons describe the journals in the panel rather than each quartile as a whole. Our findings add rheumatology to the specialties in which detectors have been applied to the published literature, with a 2021--2022 reference period in which neither detector flagged a single abstract.

Editorial policies on AI are strictest in the highest-impact rheumatology journals, including \emph{Annals of the Rheumatic Diseases}, which prohibit AI use for analytical and creative tasks and require authors to disclose the tools and prompts used~\citep{Fedorchenko2026}.

AI-text detectors may soon become as routine in editorial workflows as similarity-checking software, which most biomedical publishers already run on every submission. The main AI conferences have already moved in this direction. For instance, ICLR 2026 screened all submissions and reviews~\citep{ICLR2026}, NeurIPS 2026 Position Paper Track used Pangram (version 3.3.2) and announced the desk rejection of 178 of 969 submissions~\citep{NeurIPS2026}, while EMNLP 2026~\citep{EMNLP2026} and CoRL 2026~\citep{CoRL2026} use GPTZero to detect non-existent references.

However, AI detection tools have limitations.

\begin{itemize}
\item The first concerns accuracy. In 2023, none of 14 tools tested reached 80\% accuracy~\citep{WeberWulff2023}, although recent evaluations of current solutions found far fewer false positives~\citep{Vlasselaer2026}.
\item The second concerns authors who write in English as a second language. Many of them use LLMs for language editing, a use that most journals accept provided it is disclosed. Nonetheless, detectors do not always separate polishing from generation, and this could inflate estimates of AI-generated text. Recently, Pangram and GPTZero labeled 3.1\% and 3.4\% of human-written peer reviews as AI-generated after an LLM had only polished them~\citep{Saha2026}. In our sample, abstracts whose first author was from a country where English is not the majority language were flagged about twice as often from 2024 onwards, as other studies with Pangram found for authors from non-English-speaking or less developed countries~\citep{Evanko2025,Kowalski2026,She2026}. However, none of the 432 such abstracts from 2021--2022 was flagged by either detector (upper 95\% confidence limit, 0.85\%), so the excess more likely reflects greater use of LLMs than a bias of the detectors against non-native writing, although the detectors cannot show whether an LLM edited or drafted the text.
\item The third concerns the speed at which LLMs change. Detectors are trained on text produced by existing models, and each new release can shift the vocabulary and style that the detector has learned to recognize~\citep{Nakajima2026}. Commercial detectors also update their own models, often without notice; Pangram can change the minor version within a model series. Prevalence estimates obtained with different detector versions, or at different times, are therefore not directly comparable.
\end{itemize}

Moreover, anyone can run a manuscript through a detector before submission and rewrite it until the score falls. For authors who wrote the text themselves and receive a false positive, pre-screening may lead them to change their wording, structure or even punctuation to satisfy a classifier, distorting their original writing without any gain in transparency. In both cases, the detector stops measuring AI use and starts measuring the effort spent on avoiding detection. A systematic review of 27 studies found that detectors remain vulnerable when the text is paraphrased, translated, edited by an expert or passed through a commercial ``humanizer''~\citep{Meng2027}. Abstracts drafted with an LLM and then substantially revised by their authors, or rewritten by a journal's copy editors, may therefore have been classified as human. The secondary outcome, which also counted segments labeled AI-assisted, captures only part of this mixed writing.

Given these limitations of detection, structured disclosure may offer a more practical path toward transparency. Currently, most journals ask for a free-text statement, which rarely specifies which parts of the manuscript were affected or how. Several proposals adapt the logic of CRediT to AI~\citep{Suchikova2026,Drobniak2026}. These proposals could ask authors to state, for each section (title, abstract, introduction, methods, results, discussion) and each task (language editing, translation, drafting, literature summary, code, figures), whether generative AI was used, which tool and version, and with what degree of human oversight.

Finally, since August 2026, the EU Artificial Intelligence Act has required providers of generative AI to mark their outputs so that they can be detected, and some providers have begun to watermark text from some of their products, such as ChatGPT and Codex for users in the EU~\citep{EPCEU2024}. However, these watermarks are unlikely to replace detectors, since each provider can identify only its own models, access to their detectors is restricted, and editing or translation weakens the mark, so its absence does not prove human authorship.

\subsection{Limitations}

This study has several limitations:

\begin{itemize}
\item We had no independent record of how each abstract was written. We therefore could not estimate the sensitivity or specificity of the detectors in this sample, or determine the true prevalence of AI use.
\item AI use may differ across sections of a manuscript. An abstract classified as human-written may accompany an article in which AI was used elsewhere, and a flagged abstract gives no indication of how the rest of the article was written.
\item We assigned abstracts to years using their PubMed entry dates. The interval between drafting, submission, publication and indexing may blur the timing of changes in AI use, particularly around the release of ChatGPT.
\item The mix of publication types varied across years and journals. Reviews, case reports and guidelines follow different writing conventions, so changes in their relative frequency may have influenced the proportion of abstracts flagged by the detector.
\item The country of the first author's first affiliation is only a proxy for the language of the authors and does not identify who wrote the abstract.
\item Our study was limited to English-language abstracts of at least 150 words from fifteen rheumatology journals indexed in MEDLINE. The findings may not generalize to shorter abstracts, publications in other languages or journals outside the panel. Future studies could extend the analysis to a broader range of rheumatology journals and examine conference abstracts from the EULAR Congress and ACR Convergence.
\end{itemize}

\section{Conclusions}\label{sec:conclusions}

No abstract from 2021--2022 in fifteen MEDLINE-indexed rheumatology journals was classified as containing AI-generated text, compared with more than a third in 2026. Proportions were higher in third- than in first-quartile journals, and two independent detectors showed the same pattern. These findings are not an argument against the use of LLMs as writing assistants, which are already part of routine scientific work, including the preparation of this manuscript as reported in the disclosure statement. Rather, they document how rapidly AI-assisted writing has entered rheumatology publishing and underscore the need to shift the focus from detection alone toward transparent disclosure and clear author accountability.

\section*{Declarations}

\subsection*{Data and code availability}

The Zenodo deposit (\href{https://doi.org/10.5281/zenodo.24973430}{10.5281/zenodo.24973430}) contains the list of sampled PMIDs with their PubMed metadata, the classifications by both detectors and a SHA-256 fingerprint of each analyzed text (Supplementary Data S1); the result returned by both detectors for every submitted text, with batch and timing metadata and the abstract text replaced by its fingerprint; the Python scripts for the PubMed search, text preparation, sampling, submission to the detectors and analysis; the PubMed search files (queries, PubMed's translations, PMID lists and the checksum of each XML file); the counts used to select the journals; and the results aggregated by journal and year. Abstracts are not redistributed; they can be retrieved from PubMed with the listed PMIDs.

\subsection*{Ethics approval}

This study analyzed published abstracts and bibliographic metadata from PubMed and did not involve human participants; ethics approval was therefore not required. Results are reported in aggregate by journal and year. Supplementary Data S1 lists the PMID and the detector classifications of each sampled abstract.

\subsection*{Declaration of generative AI and AI-assisted technologies in the manuscript preparation process}

During the preparation of this work the authors used Claude Opus 5.5 (Anthropic), reasoning Extra, to assist with the code for data collection and analysis, the figures, language editing, and manuscript formatting. After using these tools, the authors reviewed and edited the content as needed and take full responsibility for the content of the published article.

\subsection*{Funding}

This research did not receive any specific grant from funding agencies in the public, commercial, or not-for-profit sectors. We requested research access to the Pangram and GPTZero interfaces, but it had not been granted when the analyses were carried out. Alfredo Madrid-García paid all costs of both detectors.

\subsection*{Competing interests}

Alfredo Madrid-García is employed by Roche as a data scientist. This work was carried out independently of that employment, without the use of company facilities, tools, data or confidential information, and the views expressed are those of the authors and do not represent those of Roche. After the analyses for this study were completed, Pangram Labs granted Alfredo Madrid-García complimentary API credits for research use in a separate, subsequent study; none of these credits were used in the present study, and Pangram Labs had no role in its design, conduct, analysis or reporting. Beatriz Merino-Barbancho declares no competing interests.

\subsection*{Author contributions}

\begin{itemize}
\item \textbf{Alfredo Madrid-García}: Conceptualization; Methodology; Software; Formal analysis; Investigation; Data curation; Visualization; Writing -- original draft; Writing -- review \& editing; Resources; Project administration.
\item \textbf{Beatriz Merino-Barbancho}: Conceptualization; Software; Visualization; Writing -- review \& editing.
\end{itemize}

\section*{Supplementary files}

\textbf{Supplementary Data S1} (Supplementary\_Data\_S1.xlsx). Spreadsheet with one row for each of the 3,150 sampled abstracts, giving the PMID, PubMed metadata, country of the first author and classifications by both detectors, and separate sheets for the 20 pilot and 20 resubmitted abstracts and for the data dictionary.

\textbf{Data and code} (data\_code.zip). Compressed folder with the files of the Zenodo deposit described in Data and code availability (code, PubMed searches, detector results and aggregated results) and a README that describes them.

\bibliographystyle{unsrtnat}
\bibliography{references}

\clearpage
\setcounter{section}{0}
\setcounter{table}{0}
\setcounter{figure}{0}
\renewcommand{\thesection}{S\arabic{section}}
\renewcommand{\thetable}{S\arabic{table}}
\renewcommand{\thefigure}{S\arabic{figure}}
\renewcommand{\theHsection}{S\arabic{section}}
\renewcommand{\theHtable}{S\arabic{table}}
\renewcommand{\theHfigure}{S\arabic{figure}}

\begin{center}
  {\Large\bfseries Supplementary Material}\\[6pt]
  {\large Detection of AI-generated text in titles and abstracts of fifteen rheumatology journals (2021--2026)}\\[4pt]
  \emph{Alfredo Madrid-García, Beatriz Merino-Barbancho}
\end{center}

\section*{Supplementary Methods}

\section{Selection of journals}\label{sec:S1}

We applied the following rules to the 58 journals in the Rheumatology category of the 2025 JCR.

\begin{itemize}
\item Journals that publish only reviews (\emph{Nature Reviews Rheumatology}, \emph{Best Practice \& Research Clinical Rheumatology}, \emph{Current Opinion in Rheumatology}, \emph{Current Rheumatology Reports}, \emph{Rheumatic Disease Clinics of North America} and \emph{Current Rheumatology Reviews}) or only case reports (\emph{Modern Rheumatology Case Reports}) were not eligible, and neither were \emph{Pediatric Rheumatology}, the only pediatric journal in the category (pediatric articles in the other journals remained eligible), and \emph{Musculoskeletal Care}, which publishes mainly physiotherapy, nursing and musculoskeletal care research. \emph{BMC Musculoskeletal Disorders}, which covers all musculoskeletal disorders, was considered eligible.
\item Journals not currently indexed in MEDLINE according to the NLM Catalog were not eligible. This excluded nine second-quartile journals (the \emph{Journal of Rheumatic Diseases}, \emph{Open Access Rheumatology: Research and Reviews}, \emph{Therapeutic Advances in Musculoskeletal Disease}, \emph{Rheumatology and Therapy}, \emph{BMC Rheumatology}, \emph{Rheumatology and Immunology Research}, \emph{Osteoarthritis and Cartilage Open}, \emph{ACR Open Rheumatology} and \emph{Rheumatology Advances in Practice}) and six third-quartile journals (\emph{Reumatologia}, the \emph{Mediterranean Journal of Rheumatology}, \emph{Rheumatology \& Autoimmunity}, the \emph{Journal of Scleroderma and Related Disorders}, the \emph{European Journal of Rheumatology} and \emph{Reumatología Clínica}).
\item In each study year, the journal had to have at least as many eligible abstracts as sampling places that year. BMC Musculoskeletal Disorders and Advances in Rheumatology met these criteria and had the same JIF (2.8) in the second quartile; we kept the order of the JCR export, which listed BMC Musculoskeletal Disorders first, so it was selected as the fifth second-quartile journal.
\end{itemize}

\section{PubMed searches}\label{sec:S2}

Ninety queries (fifteen journals by six years) were run through ESearch and EFetch. Each combined the print and electronic ISSNs, where both exist, the Entrez date range and the hasabstract filter. For example, for \emph{Annals of the Rheumatic Diseases} in 2026:

\begin{quote}\small\frenchspacing
\texttt{("0003-4967"[is] OR "1468-2060"[is]) AND ("2026/01/01"[edat] : "2026/12/01"[edat]) AND hasabstract}
\end{quote}

For 2021--2025, the range ended on 31 December. In the XML, this entry date is the PubMedPubDate element with PubStatus ``pubmed'', which we used to assign each record to a year.

\section{Text preparation}\label{sec:S3}

The text was taken from the main abstract element of each record (MedlineCitation/Article/Abstract). The sections of structured abstracts were joined into one paragraph. Abstracts were considered structured if PubMed listed labeled sections or if section headings were recognized within the text. We removed section labels, key-point and highlight boxes, publisher and copyright statements, sections on funding, trial registration and data availability, and metadata such as level of evidence, also when PubMed did not tag them as separate sections. Mentions of a registry or funder within a sentence were kept. Words were counted as whitespace-separated tokens. The text submitted to the detectors was the article title followed by a space and the prepared abstract, whereas eligibility, including the 150-word threshold, was assessed on the abstract alone. Three records had no usable English abstract after text preparation and were not eligible. The rule for key-point and highlight blocks removed the text from the first ``Key points'', ``Key messages'', ``Highlight'' or ``Highlights'' to the end of the abstract. In eight records these words were part of the authors' prose, so most of the abstract was removed and all eight fell below 150 words. Seven of them would otherwise have been eligible, and, with the same sampling keys, one would have entered the sample in place of an abstract classified as negative by both detectors, which could have changed the annual proportion for 2025 by at most 0.13 percentage points and the primary comparison by at most 0.04 points.

\section{Notices, duplicates and overlap}\label{sec:S4}

Records with the PubMed publication types Retraction Notice, Expression of Concern or Published Erratum were excluded. Articles labeled Retracted Publication kept their abstracts and remained eligible. When several records from the same journal had identical prepared abstracts, the record with the lowest PMID was kept. ACR and EULAR documents co-published in \emph{Annals of the Rheumatic Diseases} and \emph{Arthritis \& Rheumatology} were kept in both journals. No document had both copies in the sample.

\section{Sampling}\label{sec:S5}

With 600 abstracts in the reference period, the upper limit of the two-sided exact (Clopper--Pearson) 95\% confidence interval would be 0.61\% if none were positive; with 750 abstracts per year in 2024--2026 (50 per journal), an observed proportion of 10\% would have a Wilson 95\% confidence interval of 8.1\% to 12.4\%. Within each journal-year stratum, every eligible record was assigned the SHA-256 hash of a string combining the seed (20261128), the set label, the journal name, the year and the PMID. Records were sorted by this value and taken in order up to the quota. Because each record's value does not depend on the other records, adding or removing a record does not reorder the rest of the stratum. In the Q1 and Q3 journals, the pilot set (two eligible 2021--2022 abstracts per journal not included in the sample) and the repeatability set (two sampled abstracts per journal, resubmitted with the same text) were drawn with independent keys within the same scheme. Of the 600 abstracts in the reference period, 28 entered PubMed in December 2022, after the release of ChatGPT; none was positive with either detector.

\section{Detector and submission procedure}\label{sec:S6}

The 3,150 sampled abstracts were submitted in 100 batches of 5 to 50 abstracts through the batch interface of the Pangram API, with the official Python client (pangram-sdk 1.2.0) and the model selector ``pangram-4''. Within this series, the provider may change the minor version without notice, so we stored the version returned with each result; every result reported version 4.1. For each text, Pangram returned the label of each segment (i.e., AI-generated, AI-assisted or human-written) with its number of words, the number of segments with each label, the fraction of the text in each category and whether a segment appeared to have been rewritten by a ``humanizer'' tool. Each result was checked for a model version, segment counts that matched the segment labels and fractions between 0 and 1 that added up to 1 ($\pm$0.01).

Before the main run, a technical pilot with 20 eligible abstracts from 2021--2022 outside the sample checked the interface, the model version and the number of segments per abstract. The pilot also showed that the fraction of text reported as AI-generated could take residual non-zero values (for example, 6 $\times$ 10\textsuperscript{$-$44}) in abstracts with no segment labeled AI-generated. Outcomes were therefore computed from the number of segments with each label, as defined, rather than from these fractions. Twenty sampled abstracts were resubmitted after their first classification to assess repeatability.

GPTZero (model version 2026-11-04-base; detector version 5.0b) received one request per text, in the same order and with the same identifiers as Pangram; the model version was fixed in every request and checked in every response.

In total, 3,190 texts were submitted to each detector, comprising the 3,150 sampled abstracts, the 20 pilot abstracts and the 20 resubmitted for repeatability; all 3,150 sampled abstracts received a valid classification from both detectors.

\section{Statistical methods}\label{sec:S7}

For each year, we averaged the proportions classified as positive across journals, giving each journal equal weight. Period estimates gave each year equal weight. In the volume-weighted sensitivity analysis, each journal-year stratum was weighted by its number of eligible abstracts over the whole period, so each year also contributed in proportion to its volume; BMC Musculoskeletal Disorders accounted for 28.1\% of eligible abstracts and carried the most weight.

For the main estimates, Wilson 95\% confidence intervals coincide with those of the pooled proportions. When stratum weights or sample sizes differed, approximate Wilson intervals were computed using an effective sample size accounting for those differences (implemented in the deposited code). Confidence intervals reflect sampling uncertainty within the journal panel. We used Newcombe's hybrid score method for differences between proportions and an asymptotic 95\% confidence interval for Cohen's kappa.

Complementary checks showed that median submitted length was similar in positive and negative texts (264 vs 266 words with Pangram; 264 vs 267 with GPTZero). With Pangram, 2,620 of 3,150 texts (83.2\%) were analyzed as a single segment (range 1--16); in two positive abstracts (both from 2024), every segment labeled AI-generated lay within the title. The share of words in AI-generated segments reported in the main text was defined as words in AI-generated segments divided by words in all segments.

\section{Sensitivity analysis without reviews}\label{sec:S8}

This analysis repeated the annual series and the primary comparison after excluding the sampled abstracts that PubMed labels as Review, Systematic Review or Meta-Analysis. The share of these abstracts fell between periods, from 50 of 300 sampled abstracts (16.7\%) in 2021, 50 of 300 (16.7\%) in 2022 and 51 of 300 (17.0\%) in 2023 to 93 (12.4\%), 81 (10.8\%) and 106 (14.1\%) of 750 in 2024, 2025 and 2026. In 2024--2026, 89 of 280 reviews (31.8\%) and 352 of 1,970 other abstracts (17.9\%) were positive with Pangram. The analysis kept 2,719 abstracts (250, 250, 249, 657, 669 and 644 from 2021 to 2026), with at least 11 per journal and year; it used the same equal weights by journal and year and the effective sample size described in S7. Publication types were taken from the PubMed records of the sampling frame. Abstracts labeled Scoping Review or Network Meta-Analysis without any of the three excluded types (24 in the sample) were kept; excluding them as well gave a difference between periods of 18.0 points (95\% CI 16.2 to 19.8) with Pangram and 21.7 points (19.7 to 23.5) with GPTZero. In 2026, 128 of the 750 sampled abstracts were not yet indexed in MEDLINE and carried only the Journal Article label, so some recent reviews may have remained in the analysis.

\section{Country of the first author}\label{sec:S9}

The country was taken from the first institution listed in the first affiliation of the first author in PubMed. It was assigned automatically when the affiliation ended unambiguously with a country name (2,729 abstracts), and the remaining 386 recorded affiliations were reviewed manually. Sixty-four abstracts had no assignable country, 35 with no recorded affiliation and 29 naming only a department (62 of the 64 from the \emph{Journal of Clinical Rheumatology}), leaving 3,086 abstracts with a known country.

Countries were grouped into those where English is the majority language (in the sample, the United States, Canada, the United Kingdom, Australia, New Zealand, Ireland and Guernsey), and all others. Proportions by country are unweighted proportions among the sampled abstracts with a known country; in 2024--2026 every journal contributed 50 abstracts per year. Intervals and differences were computed as described in S7. The country of each abstract is given in Supplementary Data S1, and the manual decisions are deposited with the code.

\begin{table}[tbp]
\caption{Flow of PubMed records by year of entry.}\label{tab:S1}
\centering\small
\setlength{\tabcolsep}{4pt}
\begin{tabular}{@{}>{\raggedright\arraybackslash}p{\dimexpr(\linewidth-10\tabcolsep)*1400/9072\relax}>{\raggedleft\arraybackslash}p{\dimexpr(\linewidth-10\tabcolsep)*1700/9072\relax}>{\raggedleft\arraybackslash}p{\dimexpr(\linewidth-10\tabcolsep)*1500/9072\relax}>{\raggedleft\arraybackslash}p{\dimexpr(\linewidth-10\tabcolsep)*1700/9072\relax}>{\raggedleft\arraybackslash}p{\dimexpr(\linewidth-10\tabcolsep)*1400/9072\relax}>{\raggedleft\arraybackslash}p{\dimexpr(\linewidth-10\tabcolsep)*1372/9072\relax}@{}}
\toprule
\textbf{Year} & \textbf{Records with an abstract} & \textbf{Fewer than 150 words} & \textbf{Other exclusions}\textbf{\textsuperscript{a}} & \textbf{Eligible} & \textbf{Sampled} \\
\midrule
2021 & 3,895 & 150 & 4 & 3,741 & 300 \\
2022 & 3,996 & 168 & 0 & 3,828 & 300 \\
2023 & 3,641 & 218 & 1 & 3,422 & 300 \\
2024 & 3,723 & 159 & 1 & 3,563 & 750 \\
2025 & 4,243 & 141 & 2 & 4,100 & 750 \\
2026\textsuperscript{b} & 3,790 & 66 & 1 & 3,723 & 750 \\
\midrule
\textbf{Total} & \textbf{23,288} & \textbf{902} & \textbf{9} & \textbf{22,377} & \textbf{3,150} \\
\bottomrule
\end{tabular}
\tabnote{Words were counted after text preparation. \textsuperscript{a}Retraction notices, expressions of concern and errata (3), duplicate abstracts within a journal (3) and records without a usable English abstract (3). \textsuperscript{b}1 January to 1 December 2026. Counts by journal and year are available in the data repository.}
\end{table}

\begin{table}[tbp]
\caption{Agreement between Pangram and GPTZero by year of PubMed entry and journal group.}\label{tab:S2}
\centering\footnotesize
\setlength{\tabcolsep}{4pt}
\begin{tabular}{@{}>{\raggedright\arraybackslash}p{\dimexpr(\linewidth-14\tabcolsep)*1300/9072\relax}>{\raggedleft\arraybackslash}p{\dimexpr(\linewidth-14\tabcolsep)*900/9072\relax}>{\raggedleft\arraybackslash}p{\dimexpr(\linewidth-14\tabcolsep)*1000/9072\relax}>{\raggedleft\arraybackslash}p{\dimexpr(\linewidth-14\tabcolsep)*1000/9072\relax}>{\raggedleft\arraybackslash}p{\dimexpr(\linewidth-14\tabcolsep)*1150/9072\relax}>{\raggedleft\arraybackslash}p{\dimexpr(\linewidth-14\tabcolsep)*950/9072\relax}>{\raggedleft\arraybackslash}p{\dimexpr(\linewidth-14\tabcolsep)*1050/9072\relax}>{\raggedleft\arraybackslash}p{\dimexpr(\linewidth-14\tabcolsep)*1722/9072\relax}@{}}
\toprule
\textbf{Year} & \textbf{Abstracts} & \textbf{Positive with both} & \textbf{Pangram only} & \textbf{GPTZero only}\textbf{\textsuperscript{a}} & \textbf{Neither} & \textbf{Agreement, \%} & \textbf{Kappa (95\% CI)} \\
\midrule
2021 & 300 & 0 & 0 & 0 & 300 & 100.0 & ---\textsuperscript{b} \\
2022 & 300 & 0 & 0 & 0 & 300 & 100.0 & ---\textsuperscript{b} \\
2023 & 300 & 1 & 2 & 1 (1) & 296 & 99.0 & 0.40 ($-$0.15 to 0.94) \\
2024 & 750 & 17 & 8 & 31 (20) & 694 & 94.8 & 0.44 (0.30 to 0.59) \\
2025 & 750 & 99 & 21 & 49 (36) & 581 & 90.7 & 0.68 (0.61 to 0.75) \\
2026 & 750 & 258 & 38 & 70 (54) & 384 & 85.6 & 0.70 (0.65 to 0.76) \\
\midrule
2024--2026 & 2,250 & 374 & 67 & 150 (110) & 1,659 & 90.4 & 0.71 (0.68 to 0.75) \\
\addlinespace[3pt]
\multicolumn{8}{@{}l}{\textbf{\emph{Journal groups, 2024--2026}}}\\
\quad Q1 journals & 750 & 87 & 18 & 38 (29) & 607 & 92.5 & 0.71 (0.64 to 0.78) \\
\quad Q2 journals & 750 & 129 & 25 & 51 (35) & 545 & 89.9 & 0.71 (0.65 to 0.77) \\
\quad Q3 journals & 750 & 158 & 24 & 61 (46) & 507 & 88.7 & 0.71 (0.65 to 0.77) \\
\midrule
\textbf{Total} & \textbf{3,150} & \textbf{375} & \textbf{69} & \textbf{151 (111)} & \textbf{2,555} & \textbf{93.0} & \textbf{0.73 (0.70 to 0.77)} \\
\bottomrule
\end{tabular}
\tabnote{Counts are unweighted. An abstract was positive with Pangram if at least one segment was labeled AI-generated and with GPTZero if the predicted class was AI or mixed. \textsuperscript{a}In parentheses, abstracts labeled mixed by GPTZero. \textsuperscript{b}Not estimable, because no abstract was positive with either detector. Q1, Q2 and Q3, the five journals with the highest JIF in the first, second and third quartiles.}
\end{table}

\begin{figure}[tbp]
\centering
\includegraphics[width=\linewidth,height=0.82\textheight,keepaspectratio]{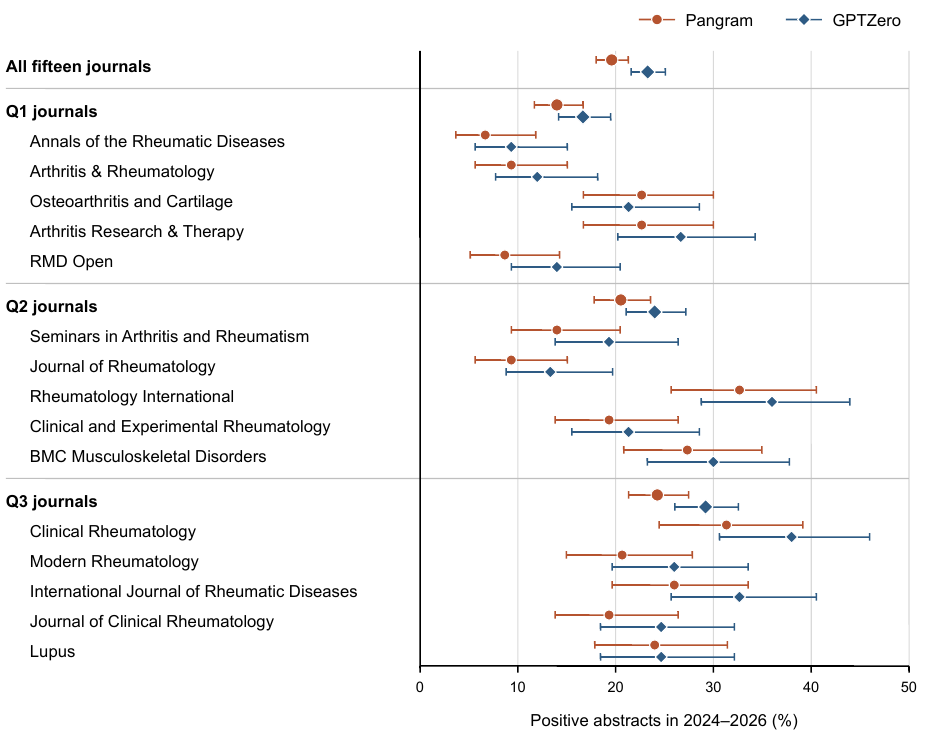}
\caption{Proportion of abstracts classified as containing AI-generated text in each journal, 2024--2026. Points are the proportion of the 150 sampled abstracts of each journal (50 per year), with Wilson score 95\% confidence intervals, for Pangram (circles) and GPTZero (diamonds); rows in bold give the estimate for all fifteen journals and for each group of five (750 abstracts each).}\label{fig:S1}
\end{figure}

\begin{table}[tbp]
\caption{Abstracts classified as containing AI-generated text, by the country of the first author.}\label{tab:S3}
\centering\small
\setlength{\tabcolsep}{4pt}
\begin{tabular}{@{}>{\raggedright\arraybackslash}p{\dimexpr(\linewidth-6\tabcolsep)*3900/9072\relax}>{\raggedleft\arraybackslash}p{\dimexpr(\linewidth-6\tabcolsep)*1172/9072\relax}>{\raggedleft\arraybackslash}p{\dimexpr(\linewidth-6\tabcolsep)*2000/9072\relax}>{\raggedleft\arraybackslash}p{\dimexpr(\linewidth-6\tabcolsep)*2000/9072\relax}@{}}
\toprule
 & \textbf{Abstracts} & \textbf{Pangram} & \textbf{GPTZero} \\
\midrule
\multicolumn{4}{@{}l}{\textbf{\emph{First author from a country where English is the majority language, n (\%; 95\% CI)}}}\\
2021--2022 & 151 & 0 (0; 0 to 2.41)\textsuperscript{a} & 0 (0; 0 to 2.41)\textsuperscript{a} \\
2023 & 88 & 1 (1.1; 0.2 to 6.2) & 0 (0; 0 to 4.11)\textsuperscript{a} \\
2024 & 191 & 2 (1.0; 0.3 to 3.7) & 4 (2.1; 0.8 to 5.3) \\
2025 & 178 & 11 (6.2; 3.5 to 10.7) & 16 (9.0; 5.6 to 14.1) \\
2026 & 198 & 47 (23.7; 18.3 to 30.1) & 50 (25.3; 19.7 to 31.7) \\
2024--2026 & 567 & 60 (10.6; 8.3 to 13.4) & 70 (12.3; 9.9 to 15.3) \\
Q1 journals, 2024--2026 & 258 & 27 (10.5; 7.3 to 14.8) & 31 (12.0; 8.6 to 16.6) \\
Q2 journals, 2024--2026 & 209 & 15 (7.2; 4.4 to 11.5) & 20 (9.6; 6.3 to 14.3) \\
Q3 journals, 2024--2026 & 100 & 18 (18.0; 11.7 to 26.7) & 19 (19.0; 12.5 to 27.8) \\
\addlinespace[3pt]
\multicolumn{4}{@{}l}{\textbf{\emph{First author from another country, n (\%; 95\% CI)}}}\\
2021--2022 & 432 & 0 (0; 0 to 0.85)\textsuperscript{a} & 0 (0; 0 to 0.85)\textsuperscript{a} \\
2023 & 206 & 2 (1.0; 0.3 to 3.5) & 2 (1.0; 0.3 to 3.5) \\
2024 & 539 & 23 (4.3; 2.9 to 6.3) & 43 (8.0; 6.0 to 10.6) \\
2025 & 559 & 109 (19.5; 16.4 to 23.0) & 132 (23.6; 20.3 to 27.3) \\
2026 & 544 & 248 (45.6; 41.4 to 49.8) & 274 (50.4; 46.2 to 54.6) \\
2024--2026 & 1,642 & 380 (23.1; 21.2 to 25.2) & 449 (27.3; 25.2 to 29.6) \\
Q1 journals, 2024--2026 & 492 & 78 (15.9; 12.9 to 19.3) & 94 (19.1; 15.9 to 22.8) \\
Q2 journals, 2024--2026 & 541 & 139 (25.7; 22.2 to 29.5) & 160 (29.6; 25.9 to 33.6) \\
Q3 journals, 2024--2026 & 609 & 163 (26.8; 23.4 to 30.4) & 195 (32.0; 28.4 to 35.8) \\
\addlinespace[3pt]
\multicolumn{4}{@{}l}{\textbf{\emph{Differences, 2024--2026, percentage points (95\% CI)}}}\\
Other $-$ English-majority countries &  & 12.6 (9.1 to 15.7) & 15.0 (11.4 to 18.3) \\
Q3 $-$ Q1 journals, English-majority countries &  & 7.5 ($-$0.1 to 16.8) & 7.0 ($-$0.9 to 16.4) \\
Q3 $-$ Q1 journals, other countries &  & 10.9 (6.1 to 15.6) & 12.9 (7.8 to 17.9) \\
\bottomrule
\end{tabular}
\tabnote{Proportions are unweighted, among the 3,086 sampled abstracts with a known country of the first author (Supplementary Methods~\ref{sec:S9}). In 2024--2026, first authors from countries where English is not the majority language accounted for 65.6\% of the abstracts with a known country in Q1, 72.1\% in Q2 and 85.9\% in Q3 journals. An abstract was positive with Pangram if at least one segment was labeled AI-generated and with GPTZero if it was classified as AI-generated or mixed. \textsuperscript{a}Upper limit of the exact Clopper--Pearson 95\% CI.}
\end{table}

\end{document}